\documentclass[a4paper,11pt]{article}
\pdfoutput=1
\usepackage{jheppub}
\makeatletter\gdef\@fpheader{\relax}\makeatother
\usepackage{amsmath,amssymb,graphicx,booktabs,array}
\newcommand{\GeV}{\,\mathrm{GeV}}\newcommand{\MeV}{\,\mathrm{MeV}}\newcommand{\keV}{\,\mathrm{keV}}
\newcommand{\qq}{\langle\bar qq\rangle}\newcommand{\ssb}{\langle\bar ss\rangle}
\newcommand{\Bso}{B_{s0}^*}\newcommand{\Dso}{D_{s0}^*}

\title{\boldmath The $B_{s0}^*(5700)$ and its partners from QCD sum rules with calibrated thresholds}

\author{Halil Mutuk}
\affiliation{Department of Physics, Faculty of Sciences, Ondokuz May{\i}s University,\\ 55139 Samsun, T\"urkiye}
\emailAdd{hmutuk@omu.edu.tr}

\abstract{%
The narrow $B_s^0\pi^0$ resonance observed by LHCb at $5698.9\pm1.6\MeV$ is interpreted as the beauty partner of the $D_{s0}^*(2317)$. We test this interpretation with QCD sum rules for the scalar--pseudoscalar and axial-vector--vector heavy-light correlators ($Q=b,c$; $q=s,u$) in the $\overline{\rm MS}$ scheme at $O(\alpha_s)$, and address two weaknesses of earlier sum-rule analyses. First, the $O(\alpha_s)$ correction to the chiral-odd quark-condensate term, which drives the parity splitting, is large and strongly scale dependent for the $b$ quark. We show that its enhanced part is the expansion of $e^{-M_{\rm pole}^2/T^2}$ in the $\overline{\rm MS}$ mass; once exponentiated, the residual correction is not enhanced and the axial-vector--vector splitting becomes scale independent. Second, the continuum thresholds of the two members of a chiral pair are treated independently: the negative-parity threshold is fixed by the measured ground-state mass, and the offset $\delta\omega=\sqrt{s_0^+}-\sqrt{s_0^-}$ is calibrated on the measured $D_{s1}(2460)$ and, with less reliability, on the broad $D_1(2430)$, and transferred to the scalar partners and to beauty by heavy-quark spin and flavour symmetry. With Borel windows in which the ground state dominates the sum rule, a separate calibration of the scalar channel on the $D_{s0}^*(2317)$ has no solution. We obtain $m(D_{s0}^*)=2.39^{+0.04}_{-0.09}\GeV$ and $m(B_{s0}^*)=5.73^{+0.05}_{-0.09}\GeV$, consistent with the $D_{s0}^*(2317)$ and the LHCb state, and predict $m(B_{s1})=5.77^{+0.05}_{-0.08}\GeV$, $m(B_0^*)=5.72^{+0.05}_{-0.11}\GeV$ and $m(B_1)=5.74^{+0.05}_{-0.11}\GeV$. The scalar decay constants $f_{B_{s0}^*}=230^{+36}_{-26}\MeV$ and $f_{D_{s0}^*}=153^{+11}_{-12}\MeV$ agree with $N_f=2+1$ lattice QCD; the axial-vector ones exceed the lattice values.}


\begin{document}
\maketitle
\flushbottom

\section{Introduction}

The $\Dso(2317)$ and $D_{s1}(2460)$ \cite{BaBar:2003oey,CLEO:2003ggt} lie about $150\MeV$ below quark-model expectations \cite{Godfrey:1985xj}, just below the $DK$ and $D^*K$ thresholds. They have been interpreted as the chiral partners of the $D_s^{(*)}$ in the chiral-doubling scenario \cite{Bardeen:2003kt,Nowak:2003ra} and as $D^{(*)}K$ bound states generated by the chiral interaction of Goldstone bosons with charmed mesons \cite{Barnes:2003dj,Kolomeitsev:2003ru,Guo:2006fu,Guo:2006rp}; lattice QCD supports a sizable $D^{(*)}K$ component \cite{Mohler:2013rwa,Lang:2014yfa,Bali:2017pdv}. Heavy-quark flavour symmetry predicted beauty analogues below the $B^{(*)}K$ thresholds \cite{Bardeen:2003kt,Guo:2006fu,Cleven:2010aw,Albaladejo:2016ztm,Lang:2015hza,Hudspith:2023loy}.

LHCb has now observed a narrow state in $B_s^0\pi^0$ at $M=5698.9\pm1.5\pm0.6\MeV$ with $\Gamma<9.8\MeV$ \cite{LHCb:2026bs0}, $74\MeV$ below the $B^-K^+$ threshold. Its spin-parity is not determined; the $0^+$ assignment is favoured, and under the alternative $1^+$ assignment, with the photon of $B_s^{*0}\to B_s^0\gamma$ not reconstructed, the mass would be $5748.3\MeV$ \cite{LHCb:2026bs0}. The $0^+$--$0^-$ splitting, $332\MeV$, nearly equals the $349\MeV$ of the charm sector. The observation has prompted a series of analyses. Two lattice calculations extrapolated to the physical point find the $\Bso$ bound by $66\pm7\MeV$ and $69\pm14\MeV$ and the $B_{s1}$ by $61\pm7\MeV$ and $77\pm11\MeV$ \cite{Hudspith:2026bs0,Guyton:2026bs0}; the second also computes the decay constants and finds the positive-parity states predominantly molecular. Unitarized heavy-meson chiral perturbation theory with lattice-constrained parameters predicts the state at $5708$--$5726\MeV$ before any fit to the LHCb spectrum, with a $BK$ compositeness of $45$--$60\%$ and the $1^+$ partner at $5741$--$5752\MeV$ \cite{Albaladejo:2026bs0}. Hidden-gauge \cite{SanchezIllana:2026hg,SanchezIllana:2026bs0} and coupled-channel \cite{He:2026bs0} analyses place the $1^+$ partner at about $5750\MeV$ and $5736$--$5745\MeV$. In constituent quark models the compact $0^+$ $\bar sb$ state lies about $100$--$120\MeV$ above the LHCb mass and is pulled down to it by the $BK$ coupling \cite{Hao:2026bs0}; unquenched and screened quark models have also been confronted with the observation \cite{Ni:2026bs0,Huang:2026sgi}. Chiral doubling reproduces the beauty gap from the charm one and predicts the $B_{s1}$ at $5747\pm2\MeV$ \cite{Nowak:2026bs0}. A threshold cusp in the $\Upsilon\phi$ spectrum has been proposed as an independent measurement of the $\Bso$ mass \cite{Fu:2026cusp}.

Sum rules have played a smaller part. In QCD sum rules (QCDSR) \cite{Shifman:1978bx} the parity splitting of heavy-light mesons has a transparent origin: the perturbative spectral functions of the scalar and pseudoscalar densities coincide for a massless light quark, because the two currents are related by a chiral rotation of the light quark, and the splitting is generated by the chiral-odd condensates $m_Q\qq$ and $m_Q\langle\bar q\sigma Gq\rangle$, which enter the two channels with opposite sign \cite{Aliev:1983ra,Reinders:1984sr,Narison:2003td}. The positive-parity $\bar sb$ states have been analyzed in a number of sum-rule studies with $\bar qQ$ currents \cite{Narison:2003td,Wang:2007mc,Wang:2008tm,Wang:2015mxa}, with uncertainties dominated by the continuum threshold. The analyses of Refs.~\cite{Wang:2007mc,Wang:2015mxa} gave $m(\Bso)=5.70\pm0.11$ and $5.70\pm0.06\GeV$, close to the LHCb mass, with the threshold chosen from an assumed gap to the first radial excitation (e.g.\ $\sqrt{s_0}\simeq m_{\rm gr}+(0.4$--$0.8)\GeV$ in Ref.~\cite{Wang:2015mxa}) rather than fixed by data. A diquark--antidiquark current gives $5.85\pm0.13\GeV$ \cite{Bracco:2010bf}, and $BK$ and $B^*K$ molecular currents give $5.97$ and $6.05\GeV$, above the thresholds \cite{Zhou:2026sr,Zhou:2025sv}; light-cone sum rules have been applied to the radiative decays of the axial-vector states \cite{Aliev:2026lc}.

Two aspects of these analyses are revisited here. The first is the continuum threshold of the positive-parity channel, which has no measured ground state to fix it in the beauty sector and which dominates the uncertainty of the $\bar qQ$ predictions. It has been taken either equal to the threshold of the negative-parity partner \cite{Narison:2003td}, as motivated by the equality of their perturbative spectral functions, which is not a consequence of QCD, or from an assumed gap to the first radial excitation \cite{Wang:2007mc,Wang:2015mxa}, which is not measured in the beauty sector. We treat the two thresholds as independent and fix the positive-parity threshold by data: the offset $\delta\omega=\sqrt{s_0^+}-\sqrt{s_0^-}$ is determined in the charm sector, where the positive-parity masses are measured, and transferred to the beauty sector with heavy-quark flavour symmetry, under which $\delta\omega$, an energy scale of the light degrees of freedom, is independent of the heavy-quark mass at leading order in $1/m_Q$ \cite{Neubert:1993mb}. With Borel windows in which the pole contribution is at least $50\%$, the offset can be calibrated on the axial-vector $D_{s1}(2460)$ but not on the scalar $D_{s0}^*(2317)$; we use the axial-vector offset for both members of the positive-parity spin doublet, as heavy-quark spin symmetry implies, so that the masses of both scalar states, the $D_{s0}^*(2317)$ and the LHCb state, are predictions. This makes them a consistency test of the hypothesis that the two scalar states are the spin partners of the axial-vector states and flavour partners of each other: whatever the internal structure of the $D_{s1}(2460)$, including its $D^*K$ component, enters the calibration, and the predictions follow if that structure respects heavy-quark symmetry. The second feature is the $O(\alpha_s)$ correction to the chiral-odd quark-condensate term \cite{Jamin:2001fw,Gelhausen:2013wia}, which is small for charm but large and strongly scale dependent for beauty. We show that its enhanced part is a mass-scheme effect that can be exponentiated, and that the residual correction is moderate and, in the axial-vector--vector channel, scale independent.

The paper is organized as follows. Section~\ref{sec:sr} sets up the sum rules, the reorganization of the chiral-odd term, the inputs, and the threshold prescription. Section~\ref{sec:results} presents the calibration in the charm sector, the beauty predictions with their uncertainty budget, the decay constants, and the comparison with experiment, lattice QCD, and effective-theory and quark-model analyses. Section~\ref{sec:discussion} discusses what the analysis does and does not establish, and Sec.~\ref{sec:summary} summarizes.

\section{Sum rules for chiral partners}
\label{sec:sr}

\subsection{Scalar and pseudoscalar channels}
\label{sec:ps}

For the currents $j_P=\bar qi\gamma_5Q$ and $j_S=\bar qQ$ we write the pole couplings as
\begin{align}
 G_P&=\langle0|\bar qi\gamma_5Q|P\rangle=\frac{f_Pm_P^2}{m_Q+m_q},\notag\\
 G_S&=\langle0|\bar qQ|S\rangle=\frac{f_Sm_S^2}{m_Q-m_q},
 \label{eq:G}
\end{align}
with $\langle0|\bar q\gamma^\mu\gamma_5Q|P\rangle=if_Pp^\mu$ and $\langle0|\bar q\gamma^\mu Q|S\rangle=f_Sp^\mu$; $f_S$ is the vector decay constant of the scalar meson computed on the lattice \cite{Bali:2017pdv,Guyton:2026bs0}. The Borel-transformed sum rules read
\begin{equation}
 G_{P,S}^2e^{-m_{P,S}^2/T^2}=\int_{M_{\rm pole}^2}^{s_0^{\mp}}\!ds\,e^{-s/T^2}\rho^{P,S}_{\rm pert}(s)+\Pi^{P,S}_{\rm cond}(T^2),
 \label{eq:sr}
\end{equation}
where $T^2$ is the Borel parameter and $s_0^-$ ($s_0^+$) the continuum threshold of the negative- (positive-) parity channel. We follow the $\overline{\rm MS}$ treatment of Ref.~\cite{Jamin:2001fw} (see also Ref.~\cite{Khodjamirian:2002pka}): $M\equiv\bar m_Q(\mu_m)$ is the running heavy-quark mass at the scale $\mu_m$, the coupling is $\alpha_s(\mu_m)$, and the cut starts at the one-loop pole mass
\begin{equation}
 M_{\rm pole}=M\big[1+a\,\delta\big],\qquad a=\frac{\alpha_s(\mu_m)}{\pi},\quad\delta=\frac43+\ell,
 \label{eq:pole}
\end{equation}
with $\ell=\ln(\mu_m^2/M^2)$. The perturbative spectral function is
\begin{align}
 \rho^{P,S}_{\rm pert}(s)=\frac{3s}{8\pi^2}\,&\lambda^{1/2}\Big(1,\frac{M^2}{s},\frac{m_q^2}{s}\Big)\Big[1-\frac{(M\mp m_q)^2}{s}\Big]\notag\\
 &\times\Big[1+a\bar F\Big(\frac{M^2}{s}\Big)\Big],
 \label{eq:pert}
\end{align}
where the upper (lower) sign refers to the pseudoscalar (scalar) channel, the light-quark mass is kept in the phase space, and
\begin{align}
 \bar F(x)=\frac23\Big\{&4{\rm Li}_2(x)+2\ln x\ln(1-x)-(5-2x)\ln(1-x)\notag\\
 &+\frac{(1-2x)(3-x)\ln x}{1-x}\notag\\
 &+\frac{3(1-3x)\ell+\tfrac12(17-33x)}{1-x}\Big\}
 \label{eq:F}
\end{align}
is the $O(\alpha_s)$ correction for a massless light quark \cite{Broadhurst:1981jk,Jamin:2001fw,Gelhausen:2013wia}, the same for both channels by the chiral symmetry of massless perturbation theory. The $O(\alpha_s^2)$ term \cite{Chetyrkin:2000mr,Chetyrkin:2001je} is chirally even and about $2\%$ of the leading term in the $\overline{\rm MS}$ scheme \cite{Jamin:2001fw}; it is not included, and the effect of a missing chirally even term on the predictions is estimated in Sec.~\ref{sec:results}.

The condensate contributions are, for the unit currents \cite{Jamin:2001fw,Gelhausen:2013wia},
\begin{align}
 \Pi^{P,S}_{\rm cond}(T^2)=e^{-z}\Big\{&\mp M\qq\Big[1-(1+z)\frac{m_q}{2M}+\frac{z^2m_q^2}{2M^2}\Big]\notag\\
 &\mp\frac{M m_0^2\qq}{2T^2}\Big(1-\frac z2\Big)+\frac1{12}\Big\langle\frac{\alpha_s}{\pi}G^2\Big\rangle\Big\}\notag\\
 \pm 2aM\qq\Big\{&\Gamma(0,z)-\big[1+(1-z)\delta\big]e^{-z}\Big\},
 \label{eq:cond}
\end{align}
with $z=M^2/T^2$ and $\Gamma(0,z)$ the incomplete gamma function. The first line is the quark condensate with its light-mass corrections, the second the mixed condensate $\langle g\bar q\sigma Gq\rangle=m_0^2\qq$ and the gluon condensate, and the last line the $O(\alpha_s)$ correction to the quark-condensate term. The four-quark condensate is negligible \cite{Jamin:2001fw,Gelhausen:2013wia}; in the factorization approximation of Ref.~\cite{Gelhausen:2013wia} it is below $1\%$ of the quark-condensate term in the charm Borel windows. The chiral-odd terms, everything proportional to $M\qq$, change sign between the two channels.

\subsection{Vector and axial-vector channels}
\label{sec:va}

For $j_V^\mu=\bar q\gamma^\mu Q$ and $j_A^\mu=\bar q\gamma^\mu\gamma_5Q$ we take the coefficient of $-g^{\mu\nu}$ of the correlator, with pole contributions $m_V^2f_V^2$ and $m_A^2f_A^2$, $\langle0|j_V^\mu|V\rangle=m_Vf_V\epsilon^\mu$, $\langle0|j_A^\mu|A\rangle=m_Af_A\epsilon^\mu$ \cite{Gelhausen:2013wia,Guyton:2026bs0}. The sum rules have the form of Eq.~\eqref{eq:sr} with
\begin{align}
 \rho^{V,A}_{\rm pert}(s)&=\frac{s}{8\pi^2}(1-x)^2(2+x)\big[1+a\bar G(x)\big]\notag\\
 &\quad+\frac{3}{8\pi^2}\big[\pm2Mm_q(1-x)-m_q^2(1+x^2)\big],
 \label{eq:pertV}
\end{align}
$x=M^2/s$, where $a\bar G(x)$ is the $O(\alpha_s)$ correction to the perturbative spectral density relative to the leading term \cite{Gelhausen:2013wia}, and the condensate contribution is
\begin{align}
 \Pi^{V,A}_{\rm cond}(T^2)=e^{-z}\Big\{&\mp M\qq\Big[1-\frac{m_qM}{2T^2}\notag\\
 &+\frac{2a}{3}\Big(3-3z\ell-4z-2ze^{z}\Gamma(0,z)\Big)\Big]\notag\\
 &\pm\frac{m_0^2\qq M^3}{4T^4}-\frac1{12}\Big\langle\frac{\alpha_s}{\pi}G^2\Big\rangle\Big\},
 \label{eq:condV}
\end{align}
with the upper sign for the vector channel. The axial-vector channel follows by reversing the sign of all chiral-odd terms.

\subsection{The chiral-odd term at $O(\alpha_s)$}
\label{sec:pe}

The splitting is controlled by the chiral-odd terms, and its reliability by that of their $O(\alpha_s)$ correction. In the scalar--pseudoscalar case the correction in Eq.~\eqref{eq:cond}, relative to the leading term, is
\begin{equation}
 2a\big[(1-z)\delta+1-e^{z}\Gamma(0,z)\big].
 \label{eq:corrP}
\end{equation}
For charm $z\simeq0.5$--$1.3$ in the Borel windows and the correction is a few percent. For beauty $z\simeq2.5$--$5.3$, and the term $-2az\delta$ makes it large: at $T^2=5\GeV^2$ the correction is $-37\%$ in the pseudoscalar and $-60\%$ in the vector channel for $\mu_m=\bar m_b$, and $-13\%$ and $-27\%$ for $\mu_m=3\GeV$, the scale dependence entering through $\delta$. This is the source of the large difference between the leading-order and $O(\alpha_s)$ evaluations of the splittings in the beauty sector.

The enhanced term has a simple origin. The leading chiral-odd contribution is $\mp M\qq e^{-M^2/T^2}$ in terms of the $\overline{\rm MS}$ mass, whereas the heavy quark propagating in the correlator is on shell at $M_{\rm pole}$, the mass at which the perturbative cut in Eq.~\eqref{eq:sr} starts. Expanding $M_{\rm pole}e^{-M_{\rm pole}^2/T^2}$ with Eq.~\eqref{eq:pole} gives
\begin{equation}
 M_{\rm pole}e^{-M_{\rm pole}^2/T^2}=Me^{-z}\big[1+a\delta(1-2z)+O(a^2)\big],
 \label{eq:expand}
\end{equation}
which contains the whole $z$-enhanced part of Eq.~\eqref{eq:corrP}. In other words, the enhanced term is the conversion of the chiral-odd term from the pole scheme, in which the heavy quark of the condensate diagram propagates on shell, to the $\overline{\rm MS}$ scheme. We therefore exponentiate it: the chiral-odd terms are evaluated with $M_{\rm pole}$ in the exponent and in the prefactor, $z\to z_p=M_{\rm pole}^2/T^2$, and only the residual $O(\alpha_s)$ correction is kept, while the perturbative term stays in the $\overline{\rm MS}$ scheme. For the quark-condensate term this is identical to Eqs.~\eqref{eq:cond} and \eqref{eq:condV} at $O(\alpha_s)$; the residual corrections are
\begin{align}
 &P,S:\quad a\big[\delta+2-2e^{z_p}\Gamma(0,z_p)\big],\label{eq:resP}\\
 &V,A:\quad a\big[2-\tfrac43z_pe^{z_p}\Gamma(0,z_p)-\delta\big],\label{eq:resV}
\end{align}
multiplying $\mp(M_{\rm pole}/M)M\qq e^{-z_p}$, in which $M\qq$ is the renormalization-group-invariant product. Neither residual grows with $z$, since $z_pe^{z_p}\Gamma(0,z_p)\to1$ for large $z_p$. The vector--axial-vector residual is a few percent ($-3\%$ at $\mu_m=\bar m_b$, $+3\%$ at $3\GeV$). The scalar--pseudoscalar residual retains the term $a\delta$ and is about $+20\%$ in the beauty and $+30\%$ in the charm windows; through $\ell$ it carries the residual scale dependence of the scalar--pseudoscalar splitting discussed below. For uniformity the mixed and gluon condensates are evaluated with the same exponent. Their $O(\alpha_s)$ corrections are not known, so this introduces terms of the same order as those already neglected; evaluating them with the $\overline{\rm MS}$ exponent instead lowers the beauty masses by $16$--$41\MeV$ after the charm recalibration. We include this difference in the uncertainty budget (Table~\ref{tab:budget}). We refer to this as the pole-exponentiated (PE) evaluation, and use it as the nominal one. It makes the condensate terms consistent with the perturbative part, which is already cut at $M_{\rm pole}$, and it is a reorganization at fixed order: the two evaluations differ by $O(\alpha_s^2)$ terms, whose size we take as the truncation uncertainty.

\begin{figure}
\centering
\includegraphics[width=0.85\textwidth]{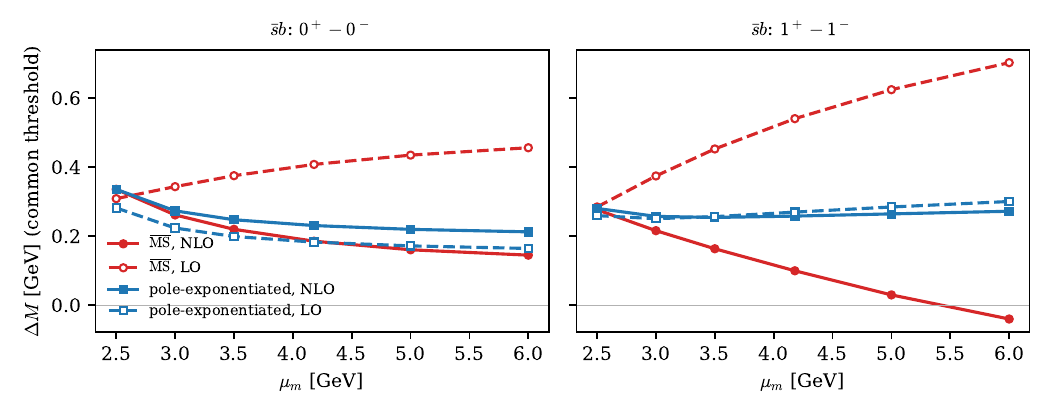}
\caption{Scale dependence of the $\bar sb$ chiral-partner splittings for the scalar--pseudoscalar (left) and the axial-vector--vector (right) pair, evaluated with a common threshold to isolate the chiral-odd term: $\overline{\rm MS}$ evaluation with (solid red) and without (dashed red) the $O(\alpha_s)$ correction to the chiral-odd quark-condensate term, and pole-exponentiated evaluation of Sec.~\ref{sec:pe} with (solid blue) and without (dashed blue) the residual correction of Eqs.~\eqref{eq:resP}, \eqref{eq:resV}.}
\label{fig:2}
\end{figure}

Figure~\ref{fig:2} shows the effect on the $\bar sb$ splittings, evaluated here with a common threshold to isolate the chiral-odd term. In the $\overline{\rm MS}$ evaluation the leading-order and $O(\alpha_s)$ splittings diverge as $\mu_m$ increases; in the axial-vector--vector channel the $O(\alpha_s)$ splitting falls from $0.28\GeV$ at $\mu_m=2.5\GeV$ to $-0.04\GeV$ at $\mu_m=6\GeV$. In the PE evaluation the leading-order and $O(\alpha_s)$ splittings stay close to each other, and the axial-vector--vector splitting varies between $0.254$ and $0.280\GeV$ over the whole range. In the scalar--pseudoscalar channel the scale dependence is reduced but not removed: the PE splitting decreases from $0.27$ to $0.23\GeV$ between $\mu_m=3$ and $4.2\GeV$. The negative-parity decay constants, in which the condensate terms are small, are unaffected by the reorganization to within $3\%$ at $\mu_m=3\GeV$.

The one-loop pole mass is used only to reorganize a fixed-order expression. The renormalon ambiguity of the pole mass \cite{Beneke:1998ui} enters at higher orders, where the exponentiated and the $\overline{\rm MS}$ evaluations differ, and is part of the truncation uncertainty. We estimate that uncertainty from the residual correction (the difference between the PE evaluation with and without Eqs.~\eqref{eq:resP}, \eqref{eq:resV}) and from the difference between the PE and $\overline{\rm MS}$ evaluations, both included in the error budget.

\subsection{Inputs and scales}
\label{sec:inputs}

The products $M\qq$ are renormalization-group invariant and are evaluated at $2\GeV$: $\bar m_b(2\GeV)\qq(2\GeV)=4.85\times(-0.277\GeV)^3\GeV$, $\bar m_c(2\GeV)\qq(2\GeV)=1.09\times(-0.277\GeV)^3\GeV$, with $\ssb/\qq=0.8$; $m_0^2=0.8\pm0.2\GeV^2$, $\langle\tfrac{\alpha_s}{\pi}G^2\rangle=0.012\GeV^4$, $\bar m_b(\bar m_b)=4.18$, $\bar m_c(\bar m_c)=1.27\GeV$, $\alpha_s(\bar m_b)=0.2245$, $\alpha_s(\bar m_c)=0.38$, $m_s(\mu_m)=80$--$100\MeV$ \cite{FLAG:2024oxs}. Masses and coupling are evolved to $\mu_m$ at two loops \cite{Jamin:2001fw}. The Borel windows are determined for each chiral pair from the criteria of Sec.~\ref{sec:thr}.

For charm we take $\mu_m=\bar m_c$ and vary it up to $2\GeV$. For beauty we take $\mu_m=3\GeV$, the default scale of Ref.~\cite{Gelhausen:2013wia}, and vary it up to $\bar m_b$. At this scale the sum rules give $f_{B_s}=231\MeV$, close to the lattice value $230.3\MeV$ \cite{FLAG:2024oxs}; at $\mu_m=\bar m_b$ they give $259\MeV$. The effect of the scale on the beauty masses is included in the uncertainty.

\subsection{Continuum thresholds}
\label{sec:thr}

The perturbative spectral functions of chiral partners coincide up to $O(m_q)$ terms, which suggests that the two continua start at similar energies, but it does not imply that the effective thresholds of two physically distinct channels are equal. We therefore treat the two thresholds as independent parameters. The negative-parity threshold $s_0^-$ is fixed, as usual, by requiring the one-pole fit of the negative-parity sum rule in the Borel window to reproduce the measured ground-state mass ($m_{D_s}$, $m_{D_s^*}$, $m_D$, $m_{D^*}$, $m_{B_s}$, $m_{B_s^*}$, $m_B$, $m_{B^*}$). The positive-parity threshold is parameterized by the offset
\begin{equation}
 \delta\omega=\sqrt{s_0^+}-\sqrt{s_0^-}.
 \label{eq:dw}
\end{equation}
In the heavy-quark limit $\sqrt{s_0}-m_Q$ tends to a flavour-independent continuum threshold of the heavy-quark effective theory \cite{Neubert:1993mb}, so that $\delta\omega$, the difference of the continuum thresholds of the two parity channels of the light degrees of freedom, is independent of the heavy-quark flavour up to $O(1/m_Q)$ corrections. In the same limit the $0^+$ and $1^+$ states form one doublet of the light degrees of freedom with $j^P=\tfrac12^+$, and the offset is the same for both. For each light flavour we fix $\delta\omega$ by requiring the axial-vector mass to reproduce the measured $D_{s1}(2460)$ or $D_1(2430)$ \cite{ParticleDataGroup:2024cfk}, use it in the scalar channel of the same charm doublet, and transfer it to the corresponding beauty channels, $s_0^+(b)=[\sqrt{s_0^-(b)}+\delta\omega]^2$. A separate calibration of the scalar channel on the $\Dso(2317)$ is not possible with the window criteria below (Sec.~\ref{sec:calib}). We assign a $50\%$ uncertainty to the transfer to beauty. Three estimates indicate that this is conservative. The $1/m_Q$ corrections to an energy of the light degrees of freedom are of relative order $\Lambda_{\rm QCD}(1/m_c-1/m_b)\simeq0.2$--$0.3$. The individual thresholds $\omega_0^\pm=\sqrt{s_0^\pm}-M_{\rm pole}$, which are flavour independent in the heavy-quark limit, differ between charm and beauty by $16$--$39\%$ in our fits; if $\delta\omega$ were broken by the same relative amount, without any cancellation in the difference, the transfer would change it by at most $40\%$. Finally, since $\delta\omega$ absorbs chirally even corrections (Sec.~\ref{sec:calib}), flavour-dependent truncation effects enter its transfer: the $O(\alpha_s^2)$ estimate of Sec.~\ref{sec:calib}, which is twice as large for charm as for beauty, changes the calibrated offset by $16\%$. The charm axial-vector masses are thus inputs; the charm scalar masses, the beauty masses and all decay constants are outputs. The positive-parity pole mass and residue are fitted with $s_0^+$ in the same Borel window by least squares on a uniform $T^2$ grid.

The uncorrelated sensitivity of the splitting to the two thresholds, which motivates this procedure, is large. At the calibrated thresholds, $\partial\Delta M/\partial s_0^+=0.031$--$0.033\GeV^{-1}$ and $\partial\Delta M/\partial s_0^-=-0.041$ to $-0.044\GeV^{-1}$ in the beauty channels, and $0.055$--$0.070\GeV^{-1}$ and $-0.09$ to $-0.12\GeV^{-1}$ in the charm channels. An independent variation of $s_0^+$ by $\pm1\GeV^2$ thus moves the beauty splitting by $\pm0.03\GeV$, as much as it moves the individual masses: without a constraint on $s_0^+$ the splitting is not more stable than the masses. With $s_0^+$ tied to the charm data, the threshold uncertainty is replaced by the uncertainty of the flavour transfer, which is quoted separately. Table~\ref{tab:thr} lists the thresholds; the common-threshold choice, $\delta\omega=0$, is recovered as a special case and quoted for comparison.

The Borel windows are determined for each chiral pair, separately for charm and beauty, by the usual criteria applied to both parity channels. At the lower edge the dimension-five mixed condensate, the highest-dimension term retained, is at most $10\%$ of the OPE, and the chiral-odd quark-condensate term, which must be sizable for the method to be sensitive to the splitting, at most $65\%$. At the upper edge the pole contribution to the Borel-transformed correlator is at least $50\%$, the bound used in Ref.~\cite{Gelhausen:2013wia}. Since the thresholds are fitted in the windows and the pole contribution depends on the thresholds, windows and thresholds are determined together by iteration. Table~\ref{tab:borel} lists the windows and the criteria at their edges. The pole contribution reaches $75$--$88\%$ at the lower edges; at the upper edges the $50\%$ criterion is saturated by the negative-parity channels.

\begin{figure}
\centering
\includegraphics[width=0.9\textwidth]{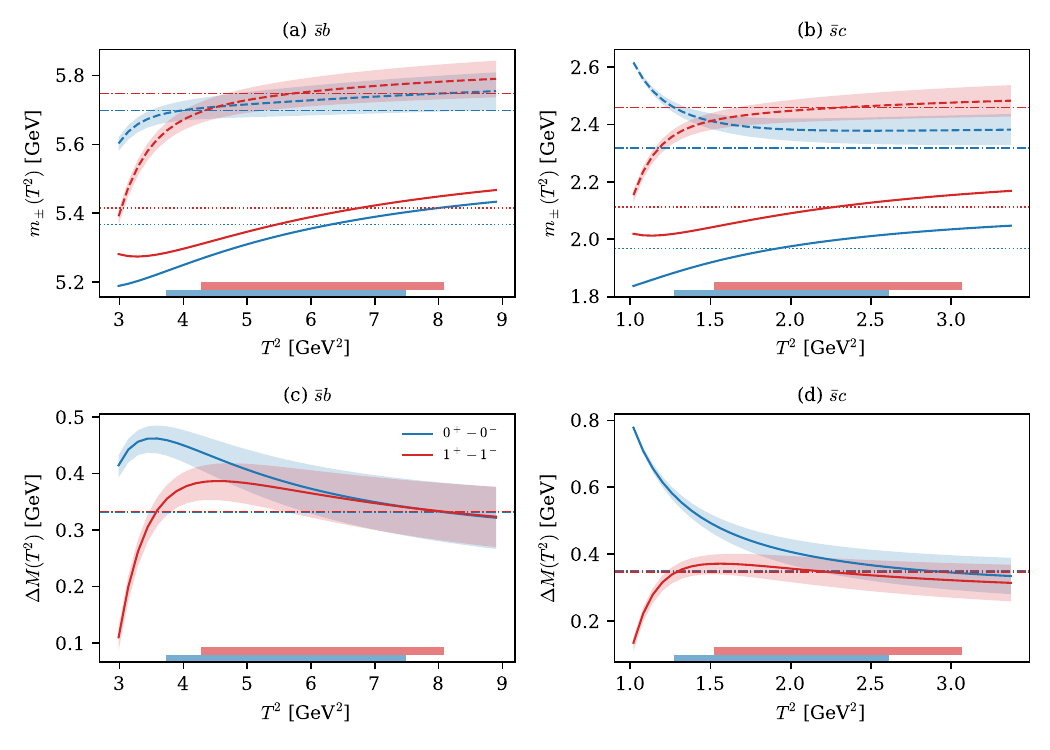}
\caption{Borel stability at the central scales (PE, NLO, calibrated thresholds). Top: local pole masses $m_\pm(T^2)$, $m_\pm^2(T^2)=-d\ln g_\pm/d(1/T^2)$, for (a) $\bar sb$ and (b) $\bar sc$, in the scalar--pseudoscalar (blue) and axial-vector--vector (red) pairs; solid lines are the negative-parity channels, whose measured masses (dotted) fix $s_0^-$, dashed lines the positive-parity channels; dash-dotted lines are the measured positive-parity masses (for the $B_{s1}$, the LHCb mass under the $1^+$ assignment). Bottom: local splittings $\Delta M(T^2)=m_+(T^2)-m_-(T^2)$ for (c) $\bar sb$ and (d) $\bar sc$. The bands show the variation $\delta\omega\to(1\pm0.5)\delta\omega$; in the charm channels they illustrate the sensitivity to $s_0^+$ around the calibrated value. The horizontal bars mark the Borel windows of the two pairs.}
\label{fig:3}
\end{figure}

Figure~\ref{fig:3} shows the local pole masses $m_\pm(T^2)$, obtained from the logarithmic derivatives of the Borel sum rules at fixed $T^2$, and the local splittings, at the calibrated thresholds. As is usual for heavy-light sum rules evaluated pointwise, the individual local masses drift across the windows, by up to $0.17\GeV$ for the negative-parity and $0.09\GeV$ for the positive-parity beauty channels. The splittings drift by about $0.05\GeV$ in the axial-vector--vector channels and by $0.12$--$0.21\GeV$ in the scalar--pseudoscalar ones, where the chiral-odd term dominates at low $T^2$. The one-pole fits average over this dependence; moving either edge of a window inwards by a quarter of its width changes the beauty masses by at most $13\MeV$ (Table~\ref{tab:budget}). The bands show the effect of the $50\%$ transfer uncertainty of $\delta\omega$, which is larger than the residual $T^2$ dependence in the axial-vector channels.

\begin{table}
\caption{Continuum thresholds (GeV$^2$) and offsets $\delta\omega$ (MeV) at the central scales, PE evaluation. For charm, $\delta\omega$ is fixed by the measured axial-vector mass and used in the scalar channel of the same light flavour; for beauty it is transferred from charm. The last column is the sensitivity $\partial\Delta M/\partial s_0^+$ (GeV$^{-1}$) at fixed $s_0^-$.}
\label{tab:thr}
\centering
\begin{tabular}{llcccc}
\toprule
pair & channel & $s_0^-$ & $s_0^+$ & $\delta\omega$ & $\partial\Delta M/\partial s_0^+$\\
\midrule
$0^+-0^-$ & $\bar sc$ & 6.13 & 7.29 & 223 (from $1^+$) & 0.065\\
 & $\bar sb$ & 35.75 & 38.46 & 223 & 0.033\\
 & $\bar qc$ & 5.60 & 6.86 & 252 (from $1^+$) & 0.055\\
 & $\bar qb$ & 34.67 & 37.71 & 252 & 0.031\\
\midrule
$1^+-1^-$ & $\bar sc$ & 6.99 & 8.21 & 223 (input) & 0.070\\
 & $\bar sb$ & 36.53 & 39.27 & 223 & 0.033\\
 & $\bar qc$ & 6.25 & 7.57 & 252 (input) & 0.068\\
 & $\bar qb$ & 35.19 & 38.25 & 252 & 0.032\\
\bottomrule
\end{tabular}

\end{table}

\begin{table}
\caption{Borel-window criteria at the central scales (PE, NLO, calibrated thresholds): pole contribution to the Borel-transformed correlator, chiral-odd quark-condensate term and dimension-five term relative to the total OPE, at the lower and upper edges of the windows, which are determined for each pair (Sec.~\ref{sec:thr}). For the non-strange pairs only the positive-parity channels are shown.}
\label{tab:borel}
\centering
\begin{tabular}{lcccc}
\toprule
channel & $T^2$ [GeV$^2$] & pole & $M\qq$ term & dim-5 term\\
\midrule
$\bar sb$, $0^-$ & 3.73 / 7.49 & 0.88 / 0.50 & 0.25 / 0.06 & 0.05 / 0.00\\
$\bar sb$, $0^+$ & 3.73 / 7.49 & 0.85 / 0.52 & 0.55 / 0.07 & 0.10 / 0.00\\
$\bar sb$, $1^-$ & 4.28 / 8.09 & 0.85 / 0.50 & 0.22 / 0.06 & 0.05 / 0.00\\
$\bar sb$, $1^+$ & 4.28 / 8.09 & 0.83 / 0.51 & 0.41 / 0.08 & 0.10 / 0.00\\
$\bar qb$, $0^+$ & 3.86 / 6.96 & 0.81 / 0.53 & 0.62 / 0.11 & 0.10 / 0.00\\
$\bar qb$, $1^+$ & 4.44 / 7.41 & 0.78 / 0.53 & 0.47 / 0.12 & 0.10 / 0.01\\
$\bar sc$, $0^-$ & 1.28 / 2.61 & 0.87 / 0.50 & 0.23 / 0.07 & 0.01 / 0.01\\
$\bar sc$, $0^+$ & 1.28 / 2.61 & 0.83 / 0.53 & 0.64 / 0.09 & 0.02 / 0.01\\
$\bar sc$, $1^-$ & 1.52 / 3.07 & 0.86 / 0.50 & 0.23 / 0.07 & 0.05 / 0.00\\
$\bar sc$, $1^+$ & 1.52 / 3.07 & 0.85 / 0.52 & 0.49 / 0.09 & 0.10 / 0.00\\
$\bar qc$, $0^+$ & 1.38 / 2.33 & 0.75 / 0.53 & 0.65 / 0.15 & 0.03 / 0.01\\
$\bar qc$, $1^+$ & 1.57 / 2.65 & 0.78 / 0.54 & 0.55 / 0.15 & 0.10 / 0.01\\
\bottomrule
\end{tabular}

\end{table}

\section{Results}
\label{sec:results}

\begin{figure}
\centering
\includegraphics[width=\textwidth]{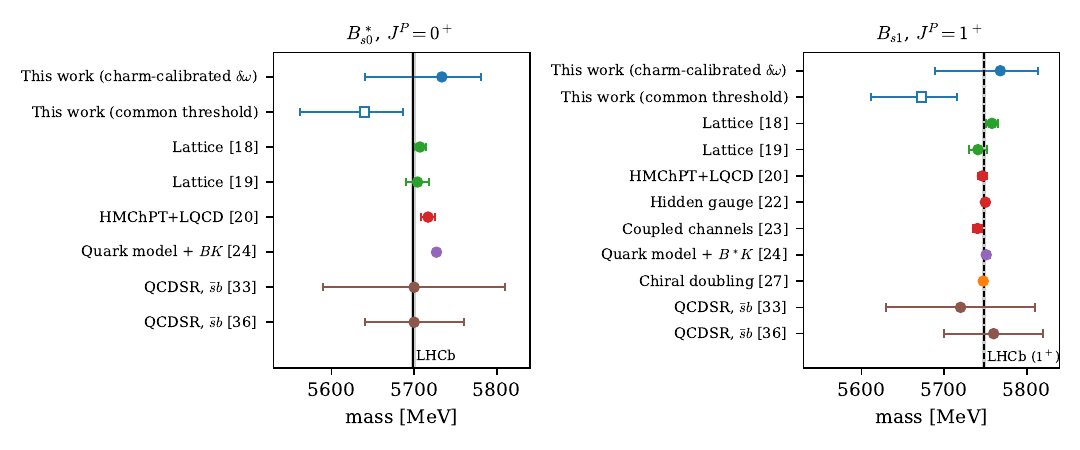}
\caption{Masses of the $\Bso$ and $B_{s1}$. This work: charm-calibrated thresholds with the full uncertainty of Table~\ref{tab:budget} (filled circles) and, for comparison, the common-threshold evaluation $\delta\omega=0$ in the same windows, with the same variations except the transfer (open squares). Lattice QCD \cite{Hudspith:2026bs0,Guyton:2026bs0}, unitarized heavy-meson chiral perturbation theory with lattice-constrained parameters before the fit to the LHCb spectrum \cite{Albaladejo:2026bs0} and its predicted $1^+$ partner, hidden-gauge \cite{SanchezIllana:2026bs0} and coupled-channel \cite{He:2026bs0} predictions for the $1^+$ partner, quark model with $B^{(*)}K$ coupling \cite{Hao:2026bs0}, chiral doubling \cite{Nowak:2026bs0}, and earlier QCD sum rules with $\bar qQ$ currents \cite{Wang:2007mc,Wang:2015mxa}. The vertical lines are the LHCb mass and, for the $B_{s1}$, the mass under the $1^+$ assignment \cite{LHCb:2026bs0}.}
\label{fig:1}
\end{figure}

\subsection{Negative-parity sector and charm calibration}
\label{sec:calib}

The masses of the negative-parity mesons fix $s_0^-$, and their decay constants are outputs that check the negative-parity side of each pair (Table~\ref{tab:dc}). With respect to the lattice they are high by $9$--$22\%$ for $f_B$, $f_{B^*}$ and $f_{B_s^*}$ and low by $13$--$16\%$ for the charm pseudoscalars; $f_{B_s}$, $f_{D_s^*}$ and $f_{D^*}$ agree with the lattice within their uncertainties. The sum rules of Ref.~\cite{Gelhausen:2013wia}, which include the $O(\alpha_s^2)$ term, give $f_D=201^{+12}_{-13}\MeV$ and $f_{D_s}=238^{+13}_{-23}\MeV$, between our values and the lattice ones. Part of the difference is the scale: at their default $\mu_m=1.5\GeV$ our values rise by $4\MeV$, and at $2\GeV$ by $9$--$10\MeV$; the missing $O(\alpha_s^2)$ term accounts for only a few MeV (see below), and the remainder reflects the different determination of thresholds and windows: Ref.~\cite{Gelhausen:2013wia} fixes $s_0$ separately at each $T^2$ from the differentiated sum rule. To estimate how a missing chirally even perturbative term affects the calibration, we multiply the perturbative spectral densities of both parity channels by $1+\kappa$. At fixed thresholds, $\kappa=\pm0.1$ changes the charm residues by $3$--$5\%$, the negative-parity masses by $5$--$12\MeV$ and the positive-parity masses by $15$--$38\MeV$ in the opposite direction, so that the splittings move by $20$--$50\MeV$; such a term does not cancel in the splitting. Once $s_0^-$ is refitted and the offsets are recalibrated, however, the change is absorbed by $\delta\omega$, which moves by up to $60\MeV$ in the strange and $95\MeV$ in the non-strange channels, while the beauty masses change by at most $3\MeV$. The charm scalar masses, which are outputs, change by $+11/-8\MeV$ ($\Dso$) and $+21/-13\MeV$ ($D_0^*$), well within their truncation uncertainty. The offset is thus an effective parameter that absorbs chirally even corrections, and the predictions rely only on its transfer between spin and flavour partners. For an estimate of the actual size of the $O(\alpha_s^2)$ term we use the bound of Ref.~\cite{Gelhausen:2013wia}: at the default scales the $O(\alpha_s^2)$ terms are below $30\%$ ($15\%$) of the $O(\alpha_s)$ ones in the charm (beauty) correlators. With the $O(\alpha_s)$ share of the pole part in our windows, $13$--$35\%$, this corresponds to $\kappa_c=0.07$ and $\kappa_b=0.03$. Applied with positive sign through the full chain, it raises the beauty masses by $7$--$11\MeV$, lowers the charm scalar outputs by $6\MeV$ ($\Dso$) and $10\MeV$ ($D_0^*$), and raises the negative-parity decay constants by $1$--$3\%$ ($f_{D_s}$ and $f_D$ by $5$ and $3\MeV$) and the positive-parity ones by $4$--$7\%$. These shifts are well below the truncation uncertainty of the chiral-odd term and are not included in the budget.

The axial-vector calibration gives $\delta\omega=223\MeV$ for the strange and $252\MeV$ for the non-strange channels (Table~\ref{tab:thr}). With these offsets the scalar charm masses are $m(\Dso)=2.386^{+0.040}_{-0.088}\GeV$ and $m(D_0^*)=2.388^{+0.067}_{-0.115}\GeV$, $68$ and $45\MeV$ above the measured values and within the uncertainties, which are dominated by the truncation of the chiral-odd term. The common threshold, evaluated in the same windows, gives $2.311$ and $2.332\GeV$ for the scalar and $2.367$ and $2.318\GeV$ for the axial-vector states. In these windows, however, a common threshold violates the pole criterion at the upper edges; in windows determined for $\delta\omega=0$ the scalar masses are $2.346$ and $2.399\GeV$ and the axial-vector ones $2.382$ and $2.335\GeV$. In either case the common threshold places the axial-vector masses $75$--$95\MeV$ below the measured values.

A separate calibration of the scalar channel on the $\Dso(2317)$, as performed for the axial-vector channel, has no solution once the windows satisfy the pole criterion. Reproducing the measured mass requires a smaller $s_0^+$ than the axial-vector offset gives. This lowers the pole contribution and shortens the window, and the fit in the shorter window requires a still smaller $s_0^+$; the iteration of windows and thresholds has no fixed point. The lowest attainable $\Dso$ mass, $2.33\GeV$, is reached when $\sqrt{s_0^+}$ approaches the fitted pole mass, so that no room is left between the pole and the continuum; for the $D_0^*$ the lowest attainable mass is $2.35\GeV$. The dimension-six four-quark condensate does not change this: it would have to exceed its factorized value by a factor of $5$ ($\Dso$) to $20$ ($D_0^*$). Within a pole-plus-continuum ansatz with a dominant pole, the scalar correlator thus does not accommodate a state as light as the $\Dso(2317)$, a sum-rule analogue of its position below quark-model expectations \cite{Godfrey:1985xj}. For the broad $D_0^*(2300)$ and $D_1(2430)$, whose single-pole interpretation is ambiguous \cite{Albaladejo:2016lbb,Du:2017zvv}, the non-strange calibration and comparison are correspondingly less reliable.

\subsection{Beauty masses}

With the charm-calibrated offsets the beauty sum rules give
\begin{align}
 m(\Bso)&=5.733^{+0.047}_{-0.093}\GeV,& m(B_{s1})&=5.768^{+0.046}_{-0.079}\GeV,\notag\\
 m(B_0^*)&=5.723^{+0.050}_{-0.112}\GeV,& m(B_1)&=5.737^{+0.049}_{-0.109}\GeV.
 \label{eq:masses}
\end{align}
The uncertainty budget is given in Table~\ref{tab:budget}. Every variation is propagated through the charm calibration, i.e.\ the charm offsets are recomputed with the varied inputs before they are transferred; part of the parametric uncertainty is thereby absorbed by the calibration. The dominant uncertainties are the truncation of the chiral-odd term (the residual correction and the PE--$\overline{\rm MS}$ difference) together with the evaluation of the higher condensates, the flavour transfer of $\delta\omega$ and, in the scalar channels, the scale.

\begin{table}
\caption{Uncertainty budget of the beauty masses (MeV). Truncation: residual $O(\alpha_s)$ correction omitted, and $\overline{\rm MS}$ instead of PE evaluation of the chiral-odd term. Higher condensates: mixed and gluon condensates evaluated with the $\overline{\rm MS}$ instead of the pole exponent. Scale: $\mu_m^b\in[3,4.18]\GeV$ and $\mu_m^c\in[1.27,2]\GeV$. Transfer: $\delta\omega\to(1\pm0.5)\delta\omega$ in the beauty channels. Condensates: $m_0^2=0.8\pm0.2\GeV^2$, $\qq\pm15\%$. Quark mass: $\bar m_Q\pm0.03\GeV$. Borel window: lower or upper edge moved inwards by $25\%$ of the width. Positive and negative shifts are added in quadrature separately.}
\label{tab:budget}
\centering
\begin{tabular}{lcccc}
\toprule
source & $\Bso$ & $B_{s1}$ & $B_0^*$ & $B_1$\\
\midrule
truncation & $-63$ & $-58$ & $-83$ & $-84$\\
higher condensates & $-16$ & $-25$ & $-25$ & $-41$\\
scale & $-47$ & $-9$ & $-49$ & $-25$\\
transfer of $\delta\omega$ & $+45/-46$ & $+46/-47$ & $+47/-48$ & $+49/-50$\\
condensates & $\pm8$ & $-1$ & $\pm12$ & $+1/-4$\\
quark mass & $+2/-1$ & $+1$ & $+3/-2$ & $+1$\\
Borel window & $+11$ & $+5$ & $+13$ & $+4$\\
\midrule
total & $+47/-93$ & $+46/-79$ & $+50/-112$ & $+49/-109$\\
\bottomrule
\end{tabular}

\end{table}

The $\Bso$ mass agrees with the LHCb value, $5.699\GeV$, within its uncertainty, and with the lattice and effective-theory predictions (Fig.~\ref{fig:1} and Table~\ref{tab:mass}). This is the central result: with the parity offset measured on the $D_{s1}(2460)$ and transferred with heavy-quark spin and flavour symmetry, the sum rules place the $0^+$ partner of the $B_s$ within $35\MeV$ of the observed mass. The central value lies above the LHCb mass, as the $\Dso$ output lies above the $\Dso(2317)$; the excess is $68\MeV$ in charm and $34\MeV$ in beauty, both within the uncertainties; in Sec.~\ref{sec:hqss} both are traced to the residual $O(\alpha_s)$ correction of the scalar chiral-odd term. The common-threshold evaluation in the same windows gives $5.640^{+0.046}_{-0.078}\GeV$, $59\MeV$ below the LHCb mass, and the calibration moves the prediction up by $93\MeV$; in windows determined for $\delta\omega=0$ the common threshold gives $5.663\GeV$. Applying each variation of Table~\ref{tab:budget} to both evaluations gives $93^{+60}_{-66}\MeV$, and $93^{+40}_{-47}\MeV$ without the transfer uncertainty, which acts on the calibrated evaluation only. The earlier sum-rule values, $5.70\pm0.11$ and $5.70\pm0.06\GeV$ \cite{Wang:2007mc,Wang:2015mxa}, are closer to the LHCb mass, but they rest on a threshold chosen from an assumed gap to the radial excitation; here the threshold, and with it the prediction, is fixed by the charm data. Within the uncertainties the LHCb state is therefore consistent with being the flavour partner of the $\Dso(2317)$, in the sense that the same offset, fixed on their axial-vector partners, describes both.

The $B_{s1}$ is predicted at $5.77^{+0.05}_{-0.08}\GeV$. The lattice, effective-theory and quark-model predictions, $5.74$--$5.76\GeV$, and the mass of the LHCb peak under the $1^+$ assignment, $5.748\GeV$, lie within the uncertainty. The axial-vector prediction is dominated by the transfer of $\delta\omega$ and by the truncation. The non-strange states are predicted at $m(B_0^*)=5.72\GeV$ and $m(B_1)=5.74\GeV$, above the $B\pi$ and $B^*\pi$ thresholds, where they should be broad; the $D_1(2430)$ calibration makes these predictions effective centroids rather than pole positions.

\begin{table}
\footnotesize\setlength{\tabcolsep}{4pt}
\caption{Masses of the positive-parity heavy-light mesons (GeV). For the charm axial-vector states the measured masses are inputs of the calibration; the charm scalar masses are outputs. For the $B_{s1}$ the LHCb entry is the mass that the observed peak would have under the $1^+$ assignment. The common-threshold ($\delta\omega=0$) values, in the same windows, are $5.640$, $5.673$, $5.628$ and $5.637\GeV$ for $\Bso$, $B_{s1}$, $B_0^*$, $B_1$, and $2.311$, $2.367$, $2.332$ and $2.318\GeV$ for $\Dso$, $D_{s1}$, $D_0^*$, $D_1$. The lattice masses follow from the binding energies of Refs.~\cite{Hudspith:2026bs0,Guyton:2026bs0}. The unitarized-chiral entries are the lattice-constrained predictions before the fit to the LHCb spectrum and the $1^+$ partners of the fits \cite{Albaladejo:2026bs0}; the quark-model entry includes the $B^{(*)}K$ coupling \cite{Hao:2026bs0}. QCDSR: earlier sum rules with $\bar qQ$ currents and assumed thresholds \cite{Wang:2007mc,Wang:2015mxa}.}
\label{tab:mass}
\centering
\begin{tabular}{llcc>{\raggedright}p{2.8cm}>{\raggedright\arraybackslash}p{4.3cm}}
\toprule
state & $J^P$ & this work & experiment & lattice QCD & other approaches\\
\midrule
$B_{s0}^*$ & $0^+$ & $5.733^{+0.047}_{-0.093}$ & $5.6989\pm0.0016$ \cite{LHCb:2026bs0} & $5.707(7)$ \cite{Hudspith:2026bs0}, $5.704(14)$ \cite{Guyton:2026bs0} & $5.708$--$5.726$ \cite{Albaladejo:2026bs0}, $5.727$ \cite{Hao:2026bs0}; QCDSR: $5.70(11)$ \cite{Wang:2007mc}, $5.70(6)$ \cite{Wang:2015mxa}\\
$B_{s1}$ & $1^+$ & $5.768^{+0.046}_{-0.079}$ & [$5.7483\pm0.0016$] \cite{LHCb:2026bs0} & $5.758(7)$ \cite{Hudspith:2026bs0}, $5.741(11)$ \cite{Guyton:2026bs0} & $5.741$--$5.752$ \cite{Albaladejo:2026bs0}, $\simeq5.750$ \cite{SanchezIllana:2026bs0}, $5.736$--$5.745$ \cite{He:2026bs0}, $5.747$--$5.755$ \cite{Hao:2026bs0}, $5.747(2)$ \cite{Nowak:2026bs0}; QCDSR: $5.72(9)$ \cite{Wang:2007mc}, $5.76(6)$ \cite{Wang:2015mxa}\\
$B_0^*$ & $0^+$ & $5.723^{+0.050}_{-0.112}$ & -- & -- & QCDSR: $5.72(5)$ \cite{Wang:2015mxa}\\
$B_1$ & $1^+$ & $5.737^{+0.049}_{-0.109}$ & -- & -- & QCDSR: $5.74(5)$ \cite{Wang:2015mxa}\\
$D_{s0}^*$ & $0^+$ & $2.386^{+0.040}_{-0.088}$ & $2.3178\pm0.0005$ \cite{ParticleDataGroup:2024cfk} & $2.311\pm0.015$ \cite{Guyton:2026bs0} & \\
$D_{s1}$ & $1^+$ & input & $2.4595\pm0.0006$ \cite{ParticleDataGroup:2024cfk} & $2.443\pm0.015$ \cite{Guyton:2026bs0} & \\
$D_0^*$ & $0^+$ & $2.388^{+0.067}_{-0.115}$ & $2.343\pm0.010$ \cite{ParticleDataGroup:2024cfk} & -- & two poles \cite{Albaladejo:2016lbb,Du:2017zvv}\\
$D_1$ & $1^+$ & input & $2.412\pm0.009$ \cite{ParticleDataGroup:2024cfk} & -- & \\
\bottomrule
\end{tabular}

\end{table}

\subsection{Heavy-quark spin symmetry}
\label{sec:hqss}

In the heavy-quark limit the $0^+$ and $1^+$ states form one spin doublet, and the common offset used here is the leading-order choice. It gives a spin splitting of the $\bar sb$ positive-parity doublet $m(B_{s1})-m(\Bso)=35^{+57}_{-30}\MeV$, in agreement with the $37$--$52\MeV$ of the lattice \cite{Hudspith:2026bs0,Guyton:2026bs0} and effective-theory \cite{Albaladejo:2026bs0} analyses and close to $m(B_s^*)-m(B_s)=48\MeV$. In charm the same offset gives $m(D_{s1})-m(\Dso)=74^{+88}_{-40}\MeV$, against the measured $142\MeV$, which nearly equals $m(D_s^*)-m(D_s)=144\MeV$; for the non-strange doublets the splittings are $15^{+58}_{-50}\MeV$ (beauty) and $24^{+115}_{-67}\MeV$ (charm), against the measured $69\MeV$.

The measured charm splittings lie within the uncertainties, and the deficit has an identifiable source. Since the axial-vector mass is the calibration input, the whole uncertainty of the charm splitting comes from the scalar channel, and it is dominated by the residual $O(\alpha_s)$ correction of Eq.~\eqref{eq:resP}. In the scalar--pseudoscalar channel this residual retains the term $a\delta$ and amounts to $29\%$ of the leading chiral-odd term in the charm window and $18\%$ in the beauty window, whereas the vector--axial-vector residual of Eq.~\eqref{eq:resV} is a few percent. Omitting it lowers $m(\Dso)$ by $73\MeV$ and gives a charm splitting of $146\MeV$. The deficit is therefore of the size of the spin-dependent part of the truncation uncertainty, which only the unknown $O(\alpha_s^2)$ coefficient of the chiral-odd term can resolve. Through this term the charm and beauty scalar masses are correlated. Scaling the scalar residual by a factor $\lambda$ chosen such that the $\Dso$ output reproduces the measured mass, $\lambda=0.06$, moves the $\Bso$ to $5.692\GeV$, $7\MeV$ below the LHCb mass, with a $\bar sb$ spin splitting of $76\MeV$; at $\lambda=0.5$, where the $D_0^*$ output reproduces the measured mass, $m(\Bso)=5.711\GeV$. In this test the change that brings the charm scalar output to the $\Dso(2317)$ also brings the $\Bso$ to the LHCb mass. We do not use it as the nominal result, since it fits a truncation parameter to the data, but it shows that the excesses of the $\Dso$ output and of the $\Bso$ prediction are correlated and can have a common origin.

Spin-symmetry breaking of the offset, of relative order $\Lambda_{\rm QCD}/m_Q$, is an alternative source of the excess. It is not included as a separate uncertainty, since a separate scalar calibration that would measure it is not possible (Sec.~\ref{sec:calib}). If the $68\MeV$ excess of the $\Dso$ output were attributed entirely to it, scaling by $m_c/m_b$ would lower the $\Bso$ by about $20\MeV$, again towards the LHCb mass. A sharper statement requires the $1/m_Q$ corrections to $\delta\omega$, which are beyond this work. The common-threshold evaluation gives a $\bar sb$ splitting of $33\MeV$, but with both masses below the data.

\subsection{Decay constants and couplings}

\begin{table}
\footnotesize
\caption{Decay constants (MeV): negative-parity mesons (outputs of the sum rules with the measured masses as inputs) and positive-parity mesons (with the calibrated thresholds), compared with lattice QCD (FLAG 2024 \cite{FLAG:2024oxs} for $f_P$; Refs.~\cite{Guyton:2026bs0,Lubicz:2017asp} for $f_V$; Refs.~\cite{Bali:2017pdv} ($N_f=2$) and \cite{Guyton:2026bs0} ($N_f=2+1$) for the positive-parity states). The uncertainties combine all variations of Table~\ref{tab:budget}. $G_+/G_-$ is the ratio of couplings to the local currents, $G_S/G_P$ and $G_A/G_V$.}
\label{tab:dc}
\centering
\begin{tabular}{lcccccc}
\toprule
pair & $f_-$ & $f_-^{\rm lat}$ & $f_+$ & $f_+^{\rm lat}$ & $f_+/f_-$ & $G_+/G_-$\\
\midrule
$B_s$, $\Bso$ & $231^{+30}_{-12}$ & $230.3\pm1.3$ & $230^{+36}_{-26}$ & $207\pm15$ \cite{Guyton:2026bs0} & 1.00 & $1.18^{+0.12}_{-0.15}$\\
$B_s^*$, $B_{s1}$ & $253^{+32}_{-13}$ & $229.2\pm5.2$ \cite{Guyton:2026bs0} & $273^{+40}_{-34}$ & $196\pm19$ \cite{Guyton:2026bs0} & 1.08 & $1.15^{+0.12}_{-0.14}$\\
$B$, $B_0^*$ & $207^{+30}_{-13}$ & $190.0\pm1.3$ & $234^{+37}_{-36}$ & -- & 1.13 & $1.33^{+0.18}_{-0.23}$\\
$B^*$, $B_1$ & $226^{+28}_{-14}$ & $185.9\pm7.2$ \cite{Lubicz:2017asp} & $266^{+41}_{-46}$ & -- & 1.18 & $1.27^{+0.17}_{-0.22}$\\
$D_s$, $\Dso$ & $210\pm13$ & $249.9\pm0.5$ & $153^{+11}_{-12}$ & $114\pm11$ \cite{Bali:2017pdv}, $137\pm9$ \cite{Guyton:2026bs0} & 0.73 & $1.25^{+0.09}_{-0.12}$\\
$D_s^*$, $D_{s1}$ & $271^{+27}_{-14}$ & $272.5\pm5.2$ \cite{Guyton:2026bs0} & $268^{+29}_{-22}$ & $194\pm12$ \cite{Bali:2017pdv}, $200\pm41$ \cite{Guyton:2026bs0} & 0.99 & $1.15^{+0.08}_{-0.09}$\\
$D$, $D_0^*$ & $185^{+16}_{-14}$ & $212.0\pm0.7$ & $164^{+16}_{-21}$ & -- & 0.89 & $1.45^{+0.16}_{-0.21}$\\
$D^*$, $D_1$ & $239^{+28}_{-14}$ & $223.5\pm8.4$ \cite{Lubicz:2017asp} & $256^{+34}_{-32}$ & -- & 1.07 & $1.28^{+0.14}_{-0.18}$\\
\bottomrule
\end{tabular}

\end{table}

The scalar decay constants agree with $N_f=2+1$ lattice QCD within the uncertainties: $f_{\Bso}=230^{+36}_{-26}\MeV$ against $207\pm15\MeV$ \cite{Guyton:2026bs0}, and $f_{\Dso}=153^{+11}_{-12}\MeV$ against $137\pm9\MeV$ \cite{Guyton:2026bs0}; the $N_f=2$ value $114\pm11\MeV$ \cite{Bali:2017pdv} is lower. The axial-vector decay constants come out higher than the lattice values. For the $B_{s1}$, $f_{B_{s1}}=273^{+40}_{-34}\MeV$ against $196\pm19\MeV$ \cite{Guyton:2026bs0}, a $2\sigma$ difference. For the $D_{s1}$, $f_{D_{s1}}=268^{+29}_{-22}\MeV$ against $200\pm41\MeV$ \cite{Guyton:2026bs0} ($1.5\sigma$) and the $N_f=2$ value $194\pm12\MeV$ \cite{Bali:2017pdv} ($3\sigma$). The excess is tied to the calibration. With the common threshold the axial-vector decay constants are $231$ and $222\MeV$, closer to the lattice, but the $D_{s1}$ mass then lies $92\MeV$ below the measured one. Reproducing the measured mass requires $s_0^+$ larger by $1.2\GeV^2$, which raises the residue by about $45\MeV$. In the axial-vector channel a single pole with one effective threshold thus cannot reproduce both the mass and the decay constant of the $D_{s1}(2460)$. This is a limitation of the pole-plus-continuum ansatz for a state close to the $D^*K$ threshold, where the spectral density near threshold is not a narrow pole above a smooth continuum. Since the scalar channels use the same offset, the same mechanism raises all coupling ratios to $G_+/G_-=1.15$--$1.45$: the positive-parity states couple to the local currents somewhat more strongly than their negative-parity partners. The scalar ratios $f_S/f_P$, $1.00$ and $0.73$ in the strange beauty and charm channels, are smaller than $G_S/G_P$ because of the kinematic factors of Eq.~\eqref{eq:G}, $(M-m_q)(M+m_q)^{-1}(m_P/m_S)^2$, which are $0.85$ and $0.58$.

\section{Discussion}
\label{sec:discussion}

The analysis establishes three results. First, the large $O(\alpha_s)$ correction to the chiral-odd condensate term in the beauty sector is a mass-scheme effect: once the $z$-enhanced part is exponentiated, the residual correction is moderate, the leading-order and $O(\alpha_s)$ evaluations of the beauty splittings agree within $0.05\GeV$, and the axial-vector--vector splitting becomes scale independent. This is relevant beyond the present application, since the same term enters the $\overline{\rm MS}$ sum rules for $f_B$ and $f_{B^*}$ \cite{Jamin:2001fw,Gelhausen:2013wia}, where it is small because the condensate contribution is small. Second, with independent thresholds the splitting is as threshold sensitive as the masses, and the positive-parity threshold must be fixed by additional input. Third, with Borel windows in which the pole contribution is at least $50\%$, the offset can be fixed on the charm axial-vector states but not on the $\Dso(2317)$. Fixed on the $D_{s1}(2460)$ and transferred with heavy-quark spin and flavour symmetry, it reproduces the $\Dso(2317)$ and the LHCb mass within the uncertainties and predicts the $B_{s1}$, $B_0^*$ and $B_1$ with uncertainties of $0.05$--$0.11\GeV$.

What the analysis does not establish is the internal structure of the states. The charm offset contains whatever distinguishes the positive-parity channels from the negative-parity ones at the level of the effective threshold, including the effect of the nearby $D^{(*)}K$ thresholds, and the transfer to the scalar partners and to beauty assumes that this effect scales as heavy-quark spin and flavour symmetry imply. The success for the $\Bso$ is therefore a consistency test of the spin- and flavour-partner hypothesis, which is also the conclusion of the lattice and effective-theory analyses \cite{Albaladejo:2026bs0,Guyton:2026bs0,SanchezIllana:2026bs0}, not a determination of the $BK$ compositeness. The common-threshold evaluation, which ignores the offset, falls $59\MeV$ short of the LHCb mass in the $\bar sb$ scalar channel in the same windows and $36\MeV$ in its own windows; we do not attribute this difference to a specific mechanism. Likewise, the absence of a separate scalar calibration shows only that the $\Dso(2317)$ is lighter than a dominant pole below the continuum of the scalar correlator allows; it does not by itself determine its $DK$ content. Couplings of order unity to the local currents are what any sum rule gives for a state with a $\bar qQ$ component, and they do not discriminate between a compact and a molecular structure; the lattice analysis of Ref.~\cite{Guyton:2026bs0} finds predominantly molecular states with the same scalar decay constants as ours. Discriminating observables, such as the $B^{(*)}K$ coupling, the light-quark-mass dependence of the mass, or the isospin-violating width $\Gamma(\Bso\to B_s\pi^0)$, predicted at $10$--$100\keV$ depending on the molecular fraction \cite{Albaladejo:2026bs0,SanchezIllana:2026bs0}, require three-point or light-cone sum rules and are left for future work.

The uncertainties of the beauty masses, $50$--$110\MeV$, are larger than those of the lattice calculations, $7$--$14\MeV$ \cite{Hudspith:2026bs0,Guyton:2026bs0}. The sum rules nevertheless add three elements. First, they give the non-strange partners $B_0^*$ and $B_1$, which these lattice calculations do not address, and the decay constants of all eight states within one framework. Second, they relate the charm and beauty sectors explicitly: the same offset gives the $\Dso$ output and the $\Bso$ prediction, and the excesses of both over the data are correlated through the residual chiral-odd correction (Sec.~\ref{sec:hqss}). Third, the dominant uncertainties are tied to two specific quantities that can be computed. The truncation uncertainty is set by the $O(\alpha_s^2)$ coefficient of the chiral-odd condensate term, which has not been computed; it also governs the residual scale dependence of the scalar channel and, through the scalar residual, the charm spin splitting. The transfer uncertainty is set by the $1/m_Q$ corrections to $\delta\omega$ between spin and flavour partners, which also control the spin splittings of the doublets. The scale and transfer variations, about $45\MeV$ each for the $\Bso$, do not affect the charm scalar output and therefore cannot be reduced with the charm data alone. These two calculations are the remaining limitations of the analysis and the route to a sharper prediction.

\section{Summary}
\label{sec:summary}

We have analyzed the heavy-light scalar--pseudoscalar and axial-vector--vector correlators as chiral partners in the $\overline{\rm MS}$ scheme at $O(\alpha_s)$. Two methodological points have been addressed. The large and scale-dependent $O(\alpha_s)$ correction to the chiral-odd condensate term in the beauty sector is identified as the expansion of the pole-mass exponential, and its exponentiation leaves a residual correction that is moderate and, in the axial-vector--vector channel, scale independent. The continuum thresholds of the two parity channels are treated as independent; the positive-parity threshold is fixed through the offset $\delta\omega$, calibrated on the measured charm axial-vector masses and used for the scalar partners and for beauty by heavy-quark spin and flavour symmetry. With Borel windows in which the pole contribution is at least $50\%$, a separate calibration on the $\Dso(2317)$ has no solution. The sum rules give $m(\Dso)=2.39^{+0.04}_{-0.09}\GeV$ and $m(\Bso)=5.73^{+0.05}_{-0.09}\GeV$, consistent with the $\Dso(2317)$ and the LHCb state, and predict $m(B_{s1})=5.77^{+0.05}_{-0.08}\GeV$, $m(B_0^*)=5.72^{+0.05}_{-0.11}\GeV$ and $m(B_1)=5.74^{+0.05}_{-0.11}\GeV$, a $\bar sb$ spin splitting of $35^{+57}_{-30}\MeV$, and $f_{\Bso}=230^{+36}_{-26}\MeV$ and $f_{\Dso}=153^{+11}_{-12}\MeV$ in agreement with $N_f=2+1$ lattice QCD; the axial-vector decay constants lie above the lattice values. Relative to a common threshold, which falls below the LHCb mass, the calibration raises the $\Bso$ mass by $93^{+60}_{-66}\MeV$. The deficit of the charm spin splitting is traced to the residual $O(\alpha_s)$ correction of the scalar chiral-odd term; adjusting it to the $\Dso(2317)$ moves the $\Bso$ to $5.69\GeV$. Within the method, the LHCb state is consistent with being the beauty flavour partner of the $\Dso(2317)$ and the spin partner of a $B_{s1}$ near $5.77\GeV$. A determination of the $J^P$ of the LHCb state and a search for the $B_{s1}$ would test the predictions directly.

\end{document}